\documentclass[11pt, oneside]{article}
\usepackage{geometry}
\usepackage{amssymb}
\usepackage{mathtools}
\usepackage{color}

\newcommand{\bv}{\mathbf v}
\newcommand{\as}{\mathrm{as}}

\title{The Massless Nelson Model in the Formalism of L-Functionals}

\author{
\begin{minipage}{0.96\textwidth}
\centering
\begin{tabular}{@{}c@{\qquad\qquad}c@{}}
Anatolii Korneev$^{1,2}$ & Igor Frolov$^{3}$ \\[3pt]
\end{tabular}
\small\itshape
\\
$^{1}$Beijing Institute of Mathematical Sciences and Applications,\\
Huairou District, Beijing 101408, China\\
$^{2}$Yau Mathematical Sciences Center, Tsinghua University,\\
Beijing 100084, China\\
$^{3}$Department of Mathematics,
Moscow Engineering Physics Institute,\\
31 Kashirskoe Shosse, Moscow 115409, Russia
\end{minipage}
}

\date{}

\begin{document}
\maketitle

\begin{abstract}
We formulate the massless Nelson model in terms of L-functionals and construct the analogue of the solvable Hamiltonian suggested in~\cite{FS2026}. 
The soft zero-momentum part of the Nelson interaction is
included exactly in this Hamiltonian, while the difference is treated
perturbatively.  
We study finite-time GGreen functions of smeared, number-preserving
matter observables for a single massive particle prepared with a
coherent cloud.  The mean boson number in the cloud diverges as the
infrared cutoff $\sigma$ tends to zero.  At fixed ultraviolet cutoff
we prove that every coefficient of the expansion in residual
insertions has a finite infrared limit for any normalized $L^2$
matter packet and any choice of contour branches.  The series converges
absolutely, with an $O(\sigma)$ cutoff error at fixed observation time.

\end {abstract}

\section{Introduction}\label{Section1}
\label{sec:introduction}

The infrared problem asks which scattering quantities remain meaningful
when arbitrarily low-energy massless quanta are allowed. Three questions
must be distinguished: cancellation of soft divergences in an inclusive
probability, construction of asymptotic charged states or observables,
and justification of the limiting operations used to obtain them. 
If all final bosons remain unobserved, does the response of a matter
detector at a fixed finite time have a limit as the infrared cutoff
is removed?

\subsection{Infrared results in QED}

Bloch and Nordsieck \cite{BN1937} established the basic role of unresolved soft
radiation in electron processes . 
Yennie, Frautschi and Suura \cite{YFS1961}
organized the soft singularities of perturbative QED into
exponential factors and an infrared-finite residual expansion, with
cancellation between real and virtual contributions.
Weinberg's analysis further clarified the factorization of soft-photon
effects and the role of infrared phases \cite{Weinberg1965}.

Dollard's treatment of Coulomb scattering
provides the long-range comparison principle \cite{Dollard1964}.
Chung and Kulish--Faddeev incorporated soft clouds into the incoming and
outgoing descriptions \cite{Chung1965,KF1970}. The failure of a sharp
charged one-particle mass is a structural issue: under the assumptions
of Buchholz's Gauss-law argument, electrically charged states cannot
be mass eigenstates \cite{Buchholz1986}. 

\subsection{The Nelson model and inclusive observables}

Nelson introduced the nonrelativistic particle--scalar-field model in
the study of Hamiltonian field theory \cite{Nelson1964}. We keep its
ultraviolet cutoff fixed. Fr\"ohlich analyzed its infrared and
infraparticle structure \cite{Frohlich1973}. Pizzo constructed
infrared-regularized one-particle states with quantitative control
\cite{Pizzo2003}, and subsequently developed scattering in the
one-infraparticle sector \cite{Pizzo2005}. More recently, Beaud,
Dybalski and Graf obtained a construction whose time-dependent
approximating vectors do not themselves contain an infrared cutoff;
their proof still uses infrared regularization in intermediate
estimates \cite{BDG2024}. These are nonperturbative state constructions
under their respective hypotheses. Our statement is
narrower and does not supersede them.

Dybalski related the Faddeev--Kulish and LSZ descriptions in the
low-energy Nelson model, exhibiting the real and virtual clouds and
the long-range comparison phases \cite{Dybalski2017}. 

The closest prior inclusive-observable formulation is Dybalski's
construction of inclusive collision cross-sections using asymptotic
particle detectors \cite{Dybalski2012}. It proves consistency with
ordinary scattering theory in the infrared-regular case and discusses
the remaining detector problem in the infrared-singular case. 

\subsection{L-functionals and contour generalized Green functions}

The state-functional approach represents states as positive functionals
on the Weyl/Clifford algebra. Schwarz developed the inclusive scattering
matrix in this language and related it to on-shell generalized Green
functions, or GGreen functions \cite{Schwarz2020}. The doubled evolution
organizes the same forward and backward correlations that occur in
the closed-time formalism \cite{Keldysh1965}; the use of a doubled
contour is not itself new. Schwarz's adiabatic treatment
\cite{Schwarz2026} explains the endpoint renormalization and the
inclusive functional construction, but explicitly assumes absence of
infrared and ultraviolet divergences in that argument. Applying its
extraction formulas to an infrared-singular charged channel therefore
requires additional analysis.

We follow Ref.~\cite{FS2026} in using density-diagonal reference
dynamics and exact reference GGreen functions.  We use left and right
multiplication of the density matrix, with the conventions specified
in Section \ref{Section3}.  The contour generating functional \eqref{R1} pairs the
initial density matrix $K_\sigma$ with the terminal trace
$\langle1|L_K\rangle=\operatorname{Tr}K$.  This trace sums over all
unobserved bosons.  No outgoing cloud is specified independently.

\section{The Nelson model}\label{Section2}

For definiteness we use a second-quantized massive fermion field.  The
statistics are irrelevant in the one-particle sector.  Let
\[
[a(k),a^\dagger(k')] = \delta(k-k'),\qquad
\{b(p),b^\dagger(p')\}=\delta(p-p').
\]
The massless boson dispersion is
\[
\omega(k)=|k|,
\]
and the massive-particle dispersion will first be taken to be
\[
\varepsilon(p)=\frac{p^2}{2M}.
\]
More generally one may use more general dispersion with
$|\nabla\varepsilon(p)|<1$ on the momentum region under consideration.

Let
\[
H_0=H_m+H_b,
\]
where
\[
H_m=\int d^3p\,\varepsilon(p)b^\dagger(p)b(p),\qquad
H_b=\int d^3k\,\omega(k)a^\dagger(k)a(k).
\]
Introduce the Fourier components of the massive-particle density
\[
\rho(k)=\int d^3p\, b^\dagger(p-k)b(p),\qquad
N=\rho(0)=\int d^3p\,b^\dagger(p)b(p).
\]
The interaction is
\begin{equation}
V=
\int d^3k\,v(k)
\left[
\rho(k)a^\dagger(k)+\rho(-k)a(k)
\right],
\label{Vfull}
\end{equation}
with
\begin{equation}
v(k)=g\,\frac{\chi_{\scriptscriptstyle{\rm UV}}(k)}{\sqrt{2\omega(k)}}.
\label{formfactor}
\end{equation}
Here $\chi_{\scriptscriptstyle{\rm UV}}(k)$ is smooth and compactly supported and equals one near
$k=0$.

In the one-particle representation this is the usual Nelson Hamiltonian
\[
H=\frac{P^2}{2M}+H_b+
\int d^3k\,v(k)
\left(
e^{-ikx}a^\dagger(k)+e^{ikx}a(k)
\right).
\]

The infrared problem is already visible from
\[
\frac{v(k)}{\omega(k)}\sim |k|^{-3/2},
\qquad
\int_{|k|<1}d^3k
\left|\frac{v(k)}{\omega(k)}\right|^2
\sim\int_0^1\frac{dr}{r}.
\]
Thus the soft coherent cloud is not represented by a vector in the ordinary
Fock representation after the infrared cutoff is removed.

\section{L-functionals}\label{Section3}

Let $K$ be a density matrix, or more generally let the formulas below be
understood algebraically as defining a state on the CCR/CAR algebra.  We
introduce the L-functional
\begin{equation}
L_K(\alpha^*,\alpha;\beta^*,\beta)
=
\operatorname{Tr}
\left(
e^{-\beta b^\dagger}e^{\beta^* b}
e^{-\alpha a^\dagger}e^{\alpha^*a}K
\right).
\label{Ldef}
\end{equation}
The variables $\alpha,\alpha^*$ are ordinary complex test functions and
$\beta,\beta^*$ are Grassmann test functions for fermionic matter.

It is useful to formulate left and right multiplication abstractly.  For an
operator $\widehat A$ define
\[
A_L L_K=L_{\widehat A K},\qquad
A_R L_K=L_{K\widehat A}.
\]
The two actions commute, and right multiplication reverses products,
\[
[A_L,B_R]=0,\qquad A_R B_R=(BA)_R.
\]
If
\[
i\dot K=[H,K],
\]
then linearity of \eqref{Ldef} in $K$ gives
\begin{equation}
i\frac{dL_K}{dt}=L_{HK}-L_{KH}=(H_L-H_R)L_K.
\label{Leom}
\end{equation}

Generalized Green functions (GGreen functions) are the doubled/Keldysh
correlation functions
\[
G^{a_1\ldots a_n}
=
\langle 1|
T_C (A_1(t_1))_{a_1}\cdots (A_n(t_n))_{a_n}
|L\rangle,
\qquad a_j\in\{L,R\},
\]
where $L$ and $R$ denote the left and right actions defined above.

Charged Grassmann sources additionally require a fixed
graded ordering. The inclusive quantities considered here are even and
are extracted from a normalized doubled generating functional by taking
its logarithm before source differentiation.

\section{The density-diagonal solvable Hamiltonian}\label{Section4}

Let us define
\begin{equation}
V_{\as}
=
N\int d^3k\,v(k)\chi_s(k)
\left[a^\dagger(k)+a(k)\right],
\label{Vas}
\end{equation}
and
\begin{equation}
H_{\as}=H_0+V_{\as}.
\label{Has}
\end{equation}
This is the exact scalar analogue of the density-diagonal solvable
Hamiltonian of \cite{FS2026}.  The difference
\begin{equation}
\delta V=V-V_{\as}
\label{deltaV}
\end{equation}
is treated perturbatively.

Near $k=0$, where $\chi_s=1$,
\begin{equation}
\delta V
=
\int d^3k\,v(k)
\left[
(\rho(k)-N)a^\dagger(k)
+
(\rho(-k)-N)a(k)
\right].
\label{deltaVsoft}
\end{equation}

\subsection{Exact solution}

Since $N$ commutes with $H_m$ and with all boson operators, $H_{\as}$ is a
van Hove-type exactly solvable Hamiltonian.  Put
\begin{equation}
f(k)=\frac{v(k)\chi_s(k)}{\omega(k)}.
\label{fv}
\end{equation}

The shifted boson
\begin{equation}
A(k)=a(k)+f(k)N
\label{Aa}
\end{equation}

satisfies the same CCR, and completing the square gives
\begin{equation}
H_{\as}
=
H_m+\int d^3k\,\omega(k)A^\dagger(k)A(k)
-
N^2 C_{\as},
\label{diag}
\end{equation}
where
\[
C_{\as}
=
\int d^3k\,
\frac{|v(k)|^2\chi_s(k)^2}{\omega(k)}.
\]
The last integral is infrared finite.  The cloud norm, however,
\[
\int d^3k\,|f(k)|^2,
\]
is logarithmically infrared divergent.  Therefore the shift need not be
unitarily implementable in Fock space; this is precisely why the
L-functional formulation is useful.

\subsection{Exact GGreen blocks}

The shifted boson sector is Gaussian.  Bare massive fields carry a common
soft cloud.  In the one-particle two-point function the cloud occurs through
the finite combination
\begin{equation}
\Psi(t)=
\int d^3k\,|f(k)|^2
\left(1-e^{-i\omega(k)|t|}\right).
\label{Psi}
\end{equation}
For $r=|k|$ the bound $|1-e^{-ir|t|}|\le r|t|$ makes
\eqref{Psi} absolutely convergent at each finite $t$.
The same bound applies to both signs of $t$ in the cloud factors
of the two-point kernels \eqref{cor} and \eqref{block2}.
\section{External-line factors}\label{Section5}

Since $N$ preserves matter momentum, emission in \eqref{Vas} carries
only $e^{i\omega t}$ in the free interaction picture.  Following \cite{FS2026},
we prescribe the extra phase $e^{-i\bv_p\cdot k\,t}$ on the outgoing massive line.

At an emission vertex of the full interaction \eqref{Vfull},
\[
p\longrightarrow p-k,
\]
the external-line phases multiply the boson phase to give
\begin{equation}
e^{i\omega t}
e^{i\varepsilon(p-k)t}
e^{-i\varepsilon(p)t}
=
e^{\,iD_p(k)t},
\label{phase}
\end{equation}
where
\begin{equation}
D_p(k)
=
\omega(k)+\varepsilon(p-k)-\varepsilon(p).
\label{Dexact}
\end{equation}
For
\[
\varepsilon(p)=\frac{p^2}{2M},
\]
\begin{equation}
D_p(k)
=
|k|-\frac{p}{M}\cdot k+\frac{k^2}{2M}.
\label{Dquadratic}
\end{equation}
The leading asymptotic denominator is
\begin{equation}
D_p^{(0)}(k)
=
|k|-\bv_p\cdot k,
\qquad
\bv_p=\frac{p}{M}.
\label{D0}
\end{equation}
With adiabatic rate $\epsilon>0$, the half-line integrals are evaluated
explicitly:
\[
\int_0^\infty dt\,e^{iD_p^{(0)}(k)t-\epsilon t}
=
\frac{i}{D_p^{(0)}(k)+i\epsilon},
\qquad
\int_{-\infty}^0 dt\,e^{iD_p^{(0)}(k)t+\epsilon t}
=
-\,\frac{i}{D_p^{(0)}(k)-i\epsilon}.
\]
Thus the incoming/outgoing half-line integrals produce
$\pm i\bigl(D_p^{(0)}(k)\pm i0\bigr)^{-1}$, the $i0$ being fixed by
$\epsilon>0$ rather than by convention.
This is the Nelson analogue of the QED eikonal denominator
$p\cdot k$.

We restrict the massive external momenta to a compact subsonic set, i.e.\
velocities below the unit boson speed of the massless field,
\begin{equation}
|\bv_p|\le v_*<1.
\label{subsonic}
\end{equation}
Then
\begin{equation}
D_p^{(0)}(k)\ge (1-v_*)|k|.
\label{lower}
\end{equation}
For the quadratic dispersion, $D_p(k)$ has the same lower bound because
$k^2/(2M)\ge0$.

\section{Perturbative approach}\label{Section6}
\subsection{Cumulant expansion}
Accordingly, perturbation theory around $H_{\mathrm{as}}$ is organized
by the generalized Wick, or cumulant expansion.  Its elementary
``fat-edge'' blocks are the complete connected reference cumulants
\[
    G_n^{(\mathrm{as})}(1,\ldots,n),
    \qquad n\geq 2,
\]
of arbitrary valence.  The exact reference dynamics is retained
inside these multipoint blocks, while the residual interaction
$\delta V=V-V_{\mathrm{as}}$ is inserted perturbatively between them.

\emph{Limiting topology.}  At every fixed perturbative order 
in the expansion parameter $\delta V$
the coefficient is a function of the external
massive data on the subsonic compact set (times and branch labels fixed).
The infrared limit is understood coefficientwise and in the weak topology
against smooth external test functions: smeared against any such test
function, the coefficient converges as $\sigma\to0$, the adiabatic rate
$\epsilon>0$ of the external-line prescription being held fixed.

\emph{GGreen blocks}
For multipoint massive Green functions one must keep the complete common
cloud factor.  In general they are not obtained from the bare two-point
function by the ordinary Wick theorem.  The natural perturbation theory is
therefore a cumulant (fat-edge) diagram technique whose unperturbed blocks
are exact multipoint GGreen functions of $H_{\as}$.

Throughout, ``amputated'' refers to removal of the appropriate exact
external two-point component of $H_{\as}$, with its packet kernel, sector
phase, and common cloud factor retained; see \eqref{block2}.  Addition and
removal components are therefore distinguished rather than replaced by one
universal scalar propagator.

\emph{External operators.} Bosonic insertions $a(k)$, $a^\dagger(k)$ and
massive insertions $b^\dagger(p)b(p-k)$ are smeared against smooth, compactly
supported test functions; equivalently, all external momenta are integrated
against smooth densities supported in the subsonic region \eqref{subsonic}.

\subsection{Observable class.}
The natural inclusive massive-particle observables are the
number-preserving bilinears
\[
    O(p,q)=b^\dagger(p)b(q).
\]
They commute with the particle-number operator,
\[
    [N,O(p,q)]=0.
\]
Since the asymptotic interaction has the form
\[
    V_{\mathrm{as}}
    =
    N\,\Phi_s,
\]
where $\Phi_s$ acts only in the bosonic sector, one also has
\[
    [V_{\mathrm{as}},O(p,q)]=0.
\]
Consequently, under the reference dynamics the evolution of such
number-preserving matter observables is generated solely by the free
massive-particle Hamiltonian,
\[
    O_{\mathrm{as}}(t)
    =
    e^{iH_m t} O e^{-iH_m t}.
\]

Charged fields $b$ and $b^\dagger$ are nevertheless useful for
representing charged external legs.  
\subsection{Infrared cutoff}
Along with the ultraviolet cutoff, we will introduce a real even soft cutoff
$\chi_s\in C_c^\infty$, equal to one for $|k|<\kappa$ and supported in
the ultraviolet region. The scale $\kappa>0$ is fixed. 

Also we introduce real even
infrared cutoffs $\chi_{{\rm IR},\sigma}\in C^\infty(\mathbb R^3)$ with
\[
 0\le\chi_{{\scriptscriptstyle{\rm IR}},\sigma}\le1,\qquad
 \chi_{{\scriptscriptstyle{\rm IR}},\sigma}=0\ (|k|\le\sigma),\qquad
 \chi_{{\scriptscriptstyle{\rm IR}},\sigma}=1\ (|k|\ge2\sigma),
\]
and use the same regulated form factor in the full interaction, reference
interaction, boundary profiles, and virtual energy term:
\begin{equation}
 v_\sigma(k)=\frac{g\chi_{\scriptscriptstyle{\rm UV}}(k)\chi_{{\scriptscriptstyle{\rm IR}},\sigma}(k)}{\sqrt{2\omega(k)}},
 \qquad f_\sigma(k)=\frac{v_\sigma(k)\chi_s(k)}{\omega(k)}.
 \label{scope:regulators}
\end{equation}
No ultraviolet-cutoff removal or ultraviolet renormalization is asserted.

\subsection{Interaction picture}
We will use the two-sided switching 
$$s(t)=e^{-\epsilon|t|}$$
 with $\epsilon>0$. Other switching prescriptions are not silently identified
with this one, since finite endpoint phases can depend on the prescription.

In the interaction picture with respect to $H_{\as,\sigma}$, put
\[
A^I(t)=e^{iH_{\as,\sigma}t}A e^{-iH_{\as,\sigma}t}.
\]
With the switching function $s(t)$  the equation of motion is
\[
i\frac{dL_I}{dt}
=s(t)\bigl[(\delta V_\sigma^I(t))_L-(\delta V_\sigma^I(t))_R\bigr]L_I.
\]

\section{The residual soft vertex}\label{Section7}

We distinguish the translation estimate on a fixed
matter packet from the denominator comparison, which requires the
external-line prescription of Section \ref{Section5}.

\subsection{Density-difference form}

In the one-particle sector 
$
\rho(k)
$
acts as a momentum translation.  Thus
\[
(\rho(k)-N)\psi(p)
=
\psi(p+k)-\psi(p)
\]
up to the harmless sign convention in the definition of $\rho(k)$.  

We assume that wave function belong to Sobolev space ($\psi\in H^1$), so
\begin{equation}
\|(\rho(k)-N)\psi\|
\le
|k|\,\|\nabla_p\psi\|.
\label{translationbound}
\end{equation}
The gain of one power of $|k|$ in
\eqref{translationbound} holds for a fixed $H^1$ packet.  For a freely
evolving packet the bound need not be uniform in time.

Since
\[
v(k)=O(|k|^{-1/2}),
\]
the residual vertex itself is
\[
v(k)(\rho(k)-N)=O(|k|^{1/2})
\]
on smooth massive-particle wave packets.

\subsection{Denominator form}

Assume that the external-line prescription of Section \ref{Section5}
supplies the matter phase to the reference attachment, giving the net
phase $e^{iD_p^{(0)}(k)t}$ for outgoing emission at leading soft order.
The full soft attachment contains
\[
\frac{v(k)}{D_p(k)\pm i0},
\]
while the reference attachment contains
\[
\frac{v(k)}{D_p^{(0)}(k)\pm i0}.
\]
For the quadratic dispersion,
\[
D_p(k)-D_p^{(0)}(k)=\frac{k^2}{2M}.
\]
Hence
\begin{align}
\frac{v(k)}{D_p(k)}
-
\frac{v(k)}{D_p^{(0)}(k)}
&=
-v(k)
\frac{k^2/(2M)}
{D_p(k)D_p^{(0)}(k)}
\nonumber\\
&=O(|k|^{-1/2}).
\label{softremainder}
\end{align}
Under this prescription, the difference in
\eqref{softremainder} gains one power of $|k|$ over the leading
$O(|k|^{-3/2})$ attachment.  The contour functional \eqref{R1} does
not specify an external-line operation that generates this phase.
The finite-time proof in Section \ref{Section8} uses \eqref{R9}--\eqref{R10} directly
and is independent of \eqref{softremainder}.

For a general dispersion,
\[
\varepsilon(p-k)-\varepsilon(p)
=
-\nabla\varepsilon(p)\cdot k+O(k^2),
\]
and the same estimate follows under the subsonic condition
$|\nabla\varepsilon(p)|\le v_*<1$.

\subsection{Reference state}
At infrared cutoff $\sigma>0$ let $\psi\in L^2(\mathbb R^3)$ with
$\|\psi\|_2=1$.  The reference state at time $t=0$ satisfies
\begin{equation}
\label{refs}
|\Psi_\sigma\rangle=|\psi\rangle\otimes|-f_\sigma\rangle,
\qquad
A_\sigma(k)|\Psi_\sigma\rangle
=[a(k)+f_\sigma(k)N]|\Psi_\sigma\rangle=0.
\end{equation}

The vacuum condition holds after smearing in $k$.
The regulated form of \eqref{diag}, with
$C_\sigma=\int d^3k\,\omega(k)|f_\sigma(k)|^2$, gives
\[
e^{-itH_{\as,\sigma}}\Psi_\sigma
=e^{itC_\sigma}(e^{-itH_m}\psi)\otimes|-f_\sigma\rangle .
\]
This identity holds for arbitrary normalized $L^2$ packets, including
those outside the domain of $H_m$.  The matter packet evolves freely,
while the coherent cloud remains stationary.  The kernel \eqref{block2}
below displays the non-diagonal momentum dependence of the packet.

Put $K_\sigma=|\Psi_\sigma\rangle\langle\Psi_\sigma|$.  For real
$f_\sigma$ and Schwartz boson sources, normal ordering in \eqref{Ldef}
gives
\[
L_{K_\sigma}(\alpha^*,\alpha;0,0)
=\exp\!\left\{\int d^3k\,f_\sigma(k)
             [\alpha(k)-\alpha^*(k)]\right\}.
\]
Since $f(k)=O(|k|^{-3/2})$ is locally integrable and the ultraviolet
cutoff is fixed, this functional has a limit on the stated test
sources.  This requires neither a limiting Fock vector nor continuity
in the full $L^2$ source norm.  The cutoff limit for smeared,
number-preserving matter observables is proved in Section \ref{Section8}.

\subsection{Weyl transformation}
Use the Weyl convention
\[
W(f)=\exp\!\left\{\int d^3k\,
[f(k)a^\dagger(k)-\overline{f(k)}a(k)]\right\}.
\]
The conditional displacement
\[
\mathcal W_\sigma
=\exp\!\left\{N\int d^3k\,f_\sigma(k)
[a^\dagger(k)-a(k)]\right\}
\]
sends $|\Psi_\sigma\rangle$ to $|\psi\rangle\otimes|\Omega\rangle$ and
gives
\[
\mathcal W_\sigma H_{\as,\sigma}\mathcal W_\sigma^\dagger
=H_m+H_b-C_\sigma N^2,
\qquad
\mathcal W_\sigma b(p)\mathcal W_\sigma^\dagger
=b(p)W(-f_\sigma).
\]
The charged-sector energies are
\begin{equation}\label{Ech}
E_{\mathrm{ch},\sigma}(\nu)
=\sum_p\varepsilon(p)n_\nu(p)-C_\sigma N_\nu^2,
\end{equation}
where the sum denotes the occupied momenta (or its continuum analogue).

\subsection{The exact one-particle block and the one-soft identification}

We distinguish particle-addition, particle-removal, and time-ordered
correlators in the normalized one-massive-particle case.  Work first at an infrared cutoff $\sigma>0$, with real coupling
and real cutoff functions, and write
\[
f_\sigma(k)=\frac{v_\sigma(k)\chi_s(k)}{\omega(k)},\qquad
C_\sigma\equiv C_{\as,\sigma}
=\int d^3k\,\omega(k)|f_\sigma(k)|^2.
\]
The initial state is
\[
|\Psi_\sigma\rangle=|\psi\rangle\otimes|-f_\sigma\rangle,
\qquad
|\psi\rangle=\int d^3p\,\psi(p)b^\dagger(p)|0_m\rangle,
\qquad \|\psi\|_2=1.
\]
Define its occupation and complementary kernels by
\[
n_\psi(p,q)=\psi(p)\overline{\psi(q)},\qquad
Q_\psi(p,q)=\delta^{3}(p-q)-n_\psi(p,q).
\]
The preparation has massive-particle number one, but charged insertions
visit the sectors $N=0,1,2$.  Consequently, $N$ must not be replaced by
one inside the charged-field evolution.

For ordered correlators it is useful to introduce the signed-time function
\[
\Xi_\sigma(t)=\int d^3k\,|f_\sigma(k)|^2
\bigl(1-e^{-i\omega(k)t}\bigr),\qquad
\Xi_\sigma(-t)=\overline{\Xi_\sigma(t)}.
\]
This does not redefine the cloud function in \eqref{Psi}: its regulated
version is $\Psi_\sigma(t)=\Xi_\sigma(|t|)$.
All expectations below are in $|\Psi_\sigma\rangle$, all charged fields
evolve with $H_{\as,\sigma}$, and the second insertion time is fixed at the
preparation time $0$.  The unordered correlators, defined without
conventional factors of $\pm i$, are
\begin{equation}\label{cor}
\begin{aligned}
G_\sigma^>(p,q;t)
:&=\langle\Psi_\sigma|b(p,t)b^\dagger(q,0)|\Psi_\sigma\rangle\\
&=e^{-i[\varepsilon(p)-3C_\sigma]t}
  e^{-\Xi_\sigma(t)}Q_\psi(p,q),\\[3pt]
G_\sigma^<(p,q;t)
:&=\langle\Psi_\sigma|b^\dagger(q,0)b(p,t)|\Psi_\sigma\rangle\\
&=e^{-i[\varepsilon(p)-C_\sigma]t}
  e^{-\Xi_\sigma(-t)}n_\psi(p,q).
\end{aligned}
\end{equation}

Here we have used the formula \eqref{Ech} keeping in mind that
the addition sequence visits $1\to2\to1$ and has energy difference
$\varepsilon(p)-3C_\sigma$; the removal sequence visits
$1\to0\to1$ and has energy difference $\varepsilon(p)-C_\sigma$.

For $f_{\sigma,t}(k)=e^{i\omega(k)t}f_\sigma(k)$, the ordered vacuum Weyl
products are
\[
\begin{aligned}
\langle\Omega|W(-f_{\sigma,t})W(f_\sigma)|\Omega\rangle
&=e^{-\Xi_\sigma(t)},\\
\langle\Omega|W(f_\sigma)W(-f_{\sigma,t})|\Omega\rangle
&=e^{-\Xi_\sigma(-t)}.
\end{aligned}
\]
Combining these identities with
$\langle\psi|b(p)b^\dagger(q)|\psi\rangle=Q_\psi(p,q)$ and
$\langle\psi|b^\dagger(q)b(p)|\psi\rangle=n_\psi(p,q)$ proves the formulas \eqref{cor}.

We use the fermionic time-ordering convention
\[
G_{\as,\sigma}^{\mathrm T}(p,q;t)
:=-i\langle\Psi_\sigma|T\,b(p,t)b^\dagger(q,0)|\Psi_\sigma\rangle
=-i\theta(t)G_\sigma^>(p,q;t)
+i\theta(-t)G_\sigma^<(p,q;t).
\]
The exact time-ordered two-point kernel is therefore
\begin{equation}
\begin{aligned}
G_{\as,\sigma}^{\mathrm T}(p,q;t)
=-i e^{-\Psi_\sigma(t)}\Bigl[\,
&\theta(t)e^{-i[\varepsilon(p)-3C_\sigma]t}Q_\psi(p,q) - \theta(-t)e^{-i[\varepsilon(p)-C_\sigma]t}n_\psi(p,q)
\Bigr].
\end{aligned}
\label{block2}
\end{equation}
Here $t\neq0$; coincident times are interpreted through one-sided limits
and the CAR.  The same $e^{-\Psi_\sigma(t)}$ occurs in both terms of the
time-ordered expression because the removal term is selected only for
$t<0$, where $\Xi_\sigma(-t)=\Xi_\sigma(|t|)$.  This does not mean that the
two unordered cloud factors coincide at positive time.

\section{Absence of IR divergences at finite times}\label{Section8}
For a real integrable switch $s$ on $I$, put $S=\int_I|s(u)|\,du$.
For the finite-time evolution $I=[0,T]$ and $s=1$, so $S=T$.
For even probes
\[
 O_J=\int d^3p\,d^3q\,J(p,q)b^\dagger(p)b(q), \quad J\in C_c^\infty(\mathbb R^6)
\]
it is convenient to use the following generating functional 
\begin{equation}
 \mathcal Z_\sigma(z)=
 \langle1|T_C\biggl[\prod_j e^{z_j (O^I_{J_j}(t_j))_{\alpha_j}}
 \exp\Bigl(-i\int_I s(u)\mathcal V_\sigma(u)\,du\Bigr)\biggr]
 |L_{K_\sigma}\rangle .
\label{R1}
\end{equation}
Derivatives at $z_j=0$ give GGreen functions, and derivatives of $\log\mathcal Z_\sigma$
give connected functions. 
Here 
$$K_\sigma=|\Psi_\sigma\rangle\langle\Psi_\sigma|,$$
$$\mathcal V_\sigma(u)=(\delta V_\sigma^I(u))_L-(\delta V_\sigma^I(u))_R,$$
$$\langle1|L_K\rangle=\operatorname{Tr}K.$$
$T_C$ orders all individual maps in increasing physical time,
with later maps acting last.
(For $u_2>u_1$ two left actions give $A_2A_1K$ and two right
actions give $KA_1A_2$.)

Assume the following:
\begin{itemize}

\item Fix the ultraviolet cutoff and the common regulator \eqref{scope:regulators}.

\item In the one-massive-particle sector prepare
$\Psi_\sigma=\psi\otimes|-f_\sigma\rangle$ at time zero, with
$\psi\in L^2(\mathbb R^3)$ and $\|\psi\|_2=1$.  

\item Choose finitely many such insertions, times $0\le t_j\le T<\infty$ and
branches $\alpha_j\in\{L,R\}$.  Fix an order at coincident times.
\end{itemize} 

With $\mathcal O=\prod_j(O^I_{J_j}(t_j))_{\alpha_j}$ coefficients of GGreen functions obtained by differentiation of \eqref{R1} are
\begin{equation}
 G_{\sigma,n}=\frac{(-i)^n}{n!}
 \int_{I^n}\prod_{\ell=1}^n [s(u_\ell)\,du_\ell]\,
 \langle1|T_C\biggl[\mathcal O\prod_{\ell=1}^n\mathcal V_\sigma(u_\ell)
 \biggr]|L_{K_\sigma}\rangle .
\label{R2}
\end{equation}

\textbf{Statement}
Under the specified conditions the coefficient with $n$ residual vertices in the contour moment
has a finite limit as $\sigma\downarrow0$, uniformly in the external times and branches.
The series over $n$ converges absolutely and its cutoff error is
$O(\sigma)$ at fixed $T$.  These conclusions also hold for the ordered
integrals with a fixed integrable switch at every vertex and fixed
input.  No velocity restriction is imposed.

\textbf{Proof.}

Let $T_ku(p)=u(p+k)$ and $B_k=T_k-\chi_s(k)I_m$, where $I_m$ is the
matter identity.  The conditional displacement sends $\Psi_\sigma$ to
$\Phi=\psi\otimes\Omega$ and leaves $O_J$ unchanged.  By \eqref{diag} the
transformed reference Hamiltonian is $H_m+H_b-C_\sigma$.  Its scalar
part cancels between the branches.  The substitution $a\mapsto a-f_\sigma$
gives
\begin{equation}
\widetilde{\delta V}_\sigma=
 \int d^3k\,v_\sigma(k)[B_ka^\dagger(k)+B_k^\dagger a(k)]
 -\int d^3k\,v_\sigma(k)f_\sigma(k)[B_k+B_k^\dagger].
\label{R9}
\end{equation}
Write the free evolution as
\[
\widetilde{\delta V}_\sigma(u)
=e^{iH_0u}\widetilde{\delta V}_\sigma e^{-iH_0u}.
\]
Put $h_\sigma=v_\sigma f_\sigma$,
$b_*=1+\|\chi_s\|_\infty$ and let $P_{\le m}$ project onto at most $m$ bosons.
Then, uniformly in $u$,
\begin{equation}
\begin{aligned}
\|(\widetilde{\delta V}_\sigma(u)-\widetilde{\delta V}_{\sigma'}(u))P_{\le m}\|
&\le b_*(\sqrt{m+1}+\sqrt m)\|v_\sigma-v_{\sigma'}\|_2 + 2b_*\|h_\sigma-h_{\sigma'}\|_1 .
\end{aligned}
\label{R10}
\end{equation}
Indeed, $\int\|a(k)\xi\|^2\,d^3k\le m\|\xi\|^2$ on this subspace.
Use Cauchy--Schwarz for annihilation and its adjoint estimate on
$P_{\le m+1}$ for creation. Free evolution preserves these subspaces.

Define $\widetilde{\delta V}_0$ directly by the limiting kernels $v$ and $h=vf$ in \eqref{R9}.
No limit of the Weyl operators is needed. Since the regulator changes
the kernels only for $r=|k|<2\sigma$, we have $\|v_\sigma-v\|_2^2=O(\int_0^{2\sigma}r\,dr)$
and $\|h_\sigma-h\|_1=O(\int_0^{2\sigma}dr)$. Hence
\[
 \|\widetilde{\delta V}_\sigma(u)P_{\le m}\|\le C\sqrt{m+1},\qquad
 \|(\widetilde{\delta V}_\sigma(u)-\widetilde{\delta V}_0(u))P_{\le m}\|\le C\sigma\sqrt{m+1}.
\]
Each matter insertion preserves boson number and
$\|O_J\|\le\|J\|_2$ on this sector.

Put $J_*=\prod_j\|J_j\|_2$.
On each branch the product starts from the shifted vacuum.
Before the $j$th residual insertion on that branch there are at most
$j-1$ bosons, so this insertion contributes at most $C\sqrt j$ to
the norm bound.  With $\ell$ vertices on the left and $n-\ell$ on
the right, the product of the two norm bounds is
$J_* C^n\sqrt{\ell!(n-\ell)!}\le J_* C^n\sqrt{n!}$.
There are $2^n$ branch assignments.  

The integral of the absolute
switching weight over $I^n$ is $S^n$, and the factor $1/n!$ in
\eqref{R2} occurs only once.  Equivalently, the weight of one
ordered simplex is $S^n/n!$.
For the cutoff difference, replace one vertex at a time.
Since $\|v_\sigma-v\|_2=O(\sigma)$ and
$\|h_\sigma-h\|_1=O(\sigma)$, each of the $n$ resulting terms
has an additional factor $\sigma$ in its bound.  Thus
\[
 |G_{\sigma,n}|\le J_*\frac{(2CS)^n}{\sqrt{n!}},\qquad
 |G_{\sigma,n}-G_{0,n}|\le J_* n\sigma\frac{(2CS)^n}{\sqrt{n!}}.
\]
Both majorants are summable at fixed $S$.  In particular,
$\sum_{n\ge0}|G_{\sigma,n}-G_{0,n}|=O(\sigma)$.
No gradient bound on $\psi$ enters this estimate.
Fixed-order connected functions inherit
the limit by finite moment--cumulant subtraction.  On the full line
$s(u)=e^{-\epsilon|u|}$ gives $S=2/\epsilon$, so this estimate supplies
no uniform adiabatic limit. 

\section{Conclusion}\label{Section9}

At fixed ultraviolet cutoff we have proved infrared finiteness of
the finite-time GGreen functions of smeared, number-preserving matter
observables in the one-massive-particle sector.  For every normalized
$L^2$ matter packet and every assignment of contour branches, the
series in the number of residual insertions converges absolutely.
Its sum has an $O(\sigma)$ cutoff error at fixed
$S=\int_I|s(t)|\,dt<\infty$.  For evolution on $[0,T]$ with $s=1$,
we have $S=T$.

The L-functional formalism incorporates the coherent cloud of
$H_{\as}$ in the reference state.  After the displacement, the
field-linear term is controlled by $\|v_\sigma\|_2$ and the induced
matter term by $\|v_\sigma f_\sigma\|_1$.  The finite-time estimate
of Section \ref{Section8} requires no subsonic restriction and no momentum derivatives
of the packet.

The estimate depends on the duration of the interaction.  For the
two-sided switch $s_\epsilon(t)=e^{-\epsilon|t|}$ on the full line,
$S=2/\epsilon$.  Thus the estimate gives no uniform control as
$\epsilon\downarrow0$ and does not establish the adiabatic limit.

\section*{Acknowledgement}
We express our deep gratitude to Professor Albert Schwarz for the main idea and the fruitful discussion of this work. 

The authors used a generative AI tool to assist with mathematical verification, literature searches, drafting, editing and formatting. 
The authors take full responsibility for the entire manuscript. AI tool is not an author.


\begin{thebibliography}{99}

\bibitem{FS2026}
I. Frolov and A. Schwarz,
\emph{Infrared Problem in Quantum Electrodynamics},     arXiv:2608.00204 [hep-th]  (2026)

\bibitem{BN1937}
F. Bloch and A. Nordsieck,
``Note on the Radiation Field of the Electron,''
\emph{Phys. Rev.} \textbf{52} (1937), 54--59.

\bibitem{YFS1961}
D. R. Yennie, S. C. Frautschi and H. Suura,
``The Infrared Divergence Phenomena and High-Energy Processes,''
\emph{Ann. Phys.} \textbf{13} (1961), 379--452.

\bibitem{Weinberg1965}
S. Weinberg, ``Infrared Photons and Gravitons,''
\emph{Phys. Rev.} \textbf{140} (1965), B516--B524.

\bibitem{Dollard1964}
J. D. Dollard, ``Asymptotic Convergence and the Coulomb Interaction,''
\emph{J. Math. Phys.} \textbf{5} (1964), 729--738.

\bibitem{Chung1965}
V. Chung, ``Infrared Divergence in Quantum Electrodynamics,''
\emph{Phys. Rev.} \textbf{140} (1965), B1110--B1122.

\bibitem{KF1970}
P. P. Kulish and L. D. Faddeev,
``Asymptotic Conditions and Infrared Divergences in Quantum Electrodynamics,''
\emph{Theor. Math. Phys.} \textbf{4} (1970), 745--757;
Russian original: \emph{Teor. Mat. Fiz.} \textbf{4} (1970), 153--170.

\bibitem{Buchholz1986}
D. Buchholz, ``Gauss' Law and the Infraparticle Problem,''
\emph{Phys. Lett. B} \textbf{174} (1986), 331--334.

\bibitem{Nelson1964}
E. Nelson,
``Interaction of Nonrelativistic Particles with a Quantized Scalar Field,''
\emph{J. Math. Phys.} \textbf{5} (1964), 1190--1197.

\bibitem{Frohlich1973}
J. Fr\"ohlich,
``On the Infrared Problem in a Model of Scalar Electrons and Massless,
Scalar Bosons,''
\emph{Ann. Inst. H. Poincar\'e A} \textbf{19} (1973), 1--103.

\bibitem{Pizzo2003}
A. Pizzo, ``One-Particle (Improper) States in Nelson's Massless Model,''
\emph{Ann. Henri Poincar\'e} \textbf{4} (2003), 439--486.

\bibitem{Pizzo2005}
A. Pizzo,
``Scattering of an Infraparticle: The One Particle Sector in Nelson's
Massless Model,''
\emph{Ann. Henri Poincar\'e} \textbf{6} (2005), 553--606.

\bibitem{BDG2024}
V. Beaud, W. Dybalski and G. M. Graf,
``Infraparticle States in the Massless Nelson Model: Revisited,''
\emph{Ann. Henri Poincar\'e} \textbf{25} (2024), 173--212.

\bibitem{Dybalski2017}
W. Dybalski,
``From Faddeev--Kulish to LSZ. Towards a Non-Perturbative Description
of Colliding Electrons,''
\emph{Nucl. Phys. B} \textbf{925} (2017), 455--469.

\bibitem{Dybalski2012}
W. Dybalski,
``Towards a Construction of Inclusive Collision Cross-Sections in the
Massless Nelson Model,''
\emph{Ann. Henri Poincar\'e} \textbf{13} (2012), 1427--1449.

\bibitem{Schwarz2020}
A. Schwarz,
``Inclusive Scattering Matrix and Scattering of Quasiparticles,''
\emph{Nucl. Phys. B} \textbf{950} (2020), 114869.

\bibitem{Keldysh1965}
L. V. Keldysh, ``Diagram Technique for Nonequilibrium Processes,''
\emph{Sov. Phys. JETP} \textbf{20} (1965), 1018--1026;
Russian original: \emph{Zh. Eksp. Teor. Fiz.} \textbf{47} (1964), 1515--1527.

\bibitem{Schwarz2026}
A. Schwarz,
``Adiabatic Definitions of Scattering Matrix and Inclusive Scattering Matrix,''
\emph{Adv. Theor. Math. Phys.} \textbf{30} (2026), 271--294.



\end{thebibliography}
\end{document}